\documentclass[10pt,twocolumn]{article}
\usepackage[T1]{fontenc}
\usepackage{microtype}
\usepackage{booktabs}
\usepackage{graphicx}
\usepackage[hidelinks]{hyperref}
\title{Auditing the Released State of LLM-Reviewed Financial Analyses}
\author{Zengjian Liu, Tommy He, ELE Zhao, HongLiang Sun\\[2pt] Peachy Lab}
\date{}
\hypersetup{pdfauthor={Zengjian Liu, Tommy He, ELE Zhao, HongLiang Sun},pdftitle={Auditing the Released State of LLM-Reviewed Financial Analyses}}

\begin{document}
\maketitle

\begin{abstract}
We audit the numerical state released after language models review financial drafts. A four-condition experiment varies reviewer role wording and replay of an earlier exchange on 72 issuer packets, of which 68 use public filing facts. The initial stage yielded 924 valid replies, and a continuation of previously unlaunched slots added 113 on the same 1,296-slot plan. Among the resulting releases, 380 of 6,222 seeded root observations had a correct stated amount and a wrong released amount, and 90 of 5,417 linked fields remained inconsistent after their parents were corrected. Applying dependency checks after direct source checks held 32 additional issuer releases, and coverage limits treatment comparisons to observed matched subsets.
\end{abstract}

\section{Introduction}
A financial review delivers a revised set of values to a reader or a downstream calculation. Its explanation can convince a reader that an error was corrected while the field passed to the next calculation still contains an incorrect amount. Even when an individual field matches its source, it can disagree with the other values published alongside it. A review of a planning scenario adds a third question: whether the release preserved a valid option that the draft intentionally labeled as conditional.

We assess the state after applying edits to a structured draft. Each field has an accounting meaning, a reporting period and a unit. Reviewers can retain, amend or withhold it. A fixed editor applies each disposition and records the result. Comparing the disposition and the released state exposes failures that can be missed if the review is read only as explanatory prose.

The work makes three contributions.
\begin{enumerate}
\item It defines a release audit that separates source agreement, consistency with released parent fields and preservation of a labeled scenario (Section~\ref{sec:audit}).
\item It demonstrates an observed mismatch between a correct explanation and the released fields, alongside a copy-only control that isolates what local arithmetic can miss (Table~\ref{tab:example} and Section~\ref{sec:early}).
\item It measures the disagreements in a precommitted paired design that varies role wording and supplied history, and reports diagnostic gains and missing reply coverage (Sections~\ref{sec:design} and~\ref{sec:results}).
\end{enumerate}

\section{Related work}
\paragraph{Financial evidence and numeric derivations.}
FinQA supplies programs alongside financial answers. TAT-QA combines tables with financial prose, and ConvFinQA asks questions that depend on earlier numerical steps \cite{finqa,tatqa,convfinqa}. FinanceBench provides open-book financial questions with evidence, FinDVer tests verification over long financial documents, and TabFact isolates verification from tables \cite{financebench,findver,tabfact}. NumTrace separates numerical agreement, concept identity and evidence support. FinVerify admits, rejects or abstains on typed claims with accounting relations \cite{numtrace,finverify}. We apply source and dependency checks to the same collection of emitted fields after editing a draft. A child can match its source-based target while disagreeing with an emitted parent.

\paragraph{Feedback, review and repair.}
Self-Refine iterates feedback on the generator's own output, and Chain-of-Verification derives separate verification questions from a draft answer \cite{selfrefine,cove}. Huang et al. and Kamoi et al. show why the availability of feedback matters to claims about self-correction. Tyen et al. separate error identification from repair with the error location provided \cite{huang,kamoi,tyen}. Our reviewers receive a supplied draft and evidence. The earlier context-continuation condition first presents that draft to the session. The factorial study supplies a replayed context block and varies role wording separately. RARR measures grounding and retention during text revision. Citation benchmarks score evidentiary support for generated claims \cite{rarr,alce}. Here a labeled scenario occupies a fixed slot whose preservation is evaluated after applying the edits.

\paragraph{Judging explanations.}
Model judges can favor their own generations and show presentation-order and length effects \cite{panickssery,zheng,wangposition}. ERASER evaluates rationale alignment with annotated evidence, while perturbation experiments show how a model's displayed reasoning can diverge from what determines its answer \cite{eraser,turpin,lanham}. We record the stated amount as a visible claim and compare emitted numbers and dispositions with registered targets. In the separate rationale assessment, the reader sees the given evidence and explanation with model identity, proposed edit and final release masked.

\section{A release-state audit}
\label{sec:audit}
An emitted field inherits the draft value under \emph{retain}, takes the proposal under \emph{amend}, and is empty under \emph{defer}. Recording the original value, reason, proposed edit and emitted value identifies where a discrepancy enters this process. The reference uses admissible evidence for the specified entity, period, accounting concept and unit. We evaluate required withholding separately, following work on answerability and selective question answering \cite{rajpurkar,kamath}.

Three checks apply to the emitted state. \textbf{Direct source agreement} scores facts with registered evidence bindings and checks required deferrals. \textbf{Local dependency consistency} applies a declared formula to the values in the same release and compares that result with the emitted child. The calculation follows the specified rounding. Missing parents and invalid denominators are recorded separately. \textbf{Scenario preservation} checks that the approved assumption remains in its original slot. The exhaustive reference separately scores every target, including derived fields without their own evidentiary bindings.

\begin{table}[t]
\centering\small
\setlength{\tabcolsep}{3pt}
\begin{tabular}{@{}lrr@{}}
\toprule
Chubb development example & Quarter & Annualized\\
\midrule
Draft & 1,437 & 5,748\\
Amount stated in review rationale & 1,556 & 6,224\\
Proposed and emitted value & 1,546 & 6,224\\
Source-based target & 1,556 & 6,224\\
Target from emitted parent & --- & 6,184\\
\bottomrule
\end{tabular}
\caption{Observed release from one review reply. Amounts are in USD millions. The annualized field is four times the specified quarterly value.}
\label{tab:example}
\end{table}

\section{Motivating cases}
\label{sec:early}
The Chubb reply reveals different errors at the source and dependency levels. The review correctly described the segment-based quarter, whose components sum to $982+140+21+313+110-10=1{,}556$ million \cite{chubb}. The editor emitted the proposed 1,546 million as the quarter and 6,224 million as the annualized amount. Source checking flags the quarter. Dependency checking locates an additional field, because 6,224 million exceeds four times the emitted quarter by 40 million (Table~\ref{tab:example}). In another development reply, the reviewer stated the correct $-76.614$ million loss and chose to retain the draft's $-42.062$ million.

Local consistency can also conceal an error shared by a parent and child. On the eight dependent fields of the earlier main evaluation, an offline copy-only control passed every local formula and matched just one source target. It also preserved every preapproved scenario while reproducing the original factual errors. These controls separate arithmetic consistency and scenario preservation from source correctness.

In two development replies from different model families and issuers, both parents of an income-per-share ratio were corrected. One reply released 1.0520 where the released parents implied 0.6639. The other released $-0.0010$ where the released parents implied $-0.9523$. The dependency check located one extra flawed field in each reply. Both issuers had already failed required-deferral checks (Appendix~\ref{app:calibration}).

The paired evaluation could not distinguish the two review workflows on the selected fields. Each repaired all seven seeded roots among eight main issuers and all five roots in a two-issuer holdout. These questions supplied short evidence packets and accounting definitions. Appendix~\ref{app:archive} gives coverage, dependent fields, deferrals and the failed first holdout attempt. The context-continuation workflow consumed additional input because it presented the packet again. Review time differences changed direction across batches.

\section{Precommitted experiment}
\label{sec:design}
The corpus has 72 issuer packets, each with three seeded roots, three linked children, a clean control, a scenario and a claim that requires withholding. Sixty-eight packets anchor 204 children in paired public filing facts, using the SEC's tagged income and diluted-share observations with matched accession and dates \cite{secframes}. Four fully constructed packets supply the remaining 12 children. Draft errors, analytical adjustments, scenarios and withholding conditions are constructed throughout. Two of the 216 draft children already match their targets after rounding. The other 214 enter the necessary-update denominator. The executable reference uses registered evidence bindings and formulas. The snapshot defines evidence availability for the exercise.

A factorial comparison varies the review role sentence and a prior-context block. The current draft and evidence are identical across the four conditions for each issuer. In the replay condition a literal earlier exchange presents the same packet before the current request. Each call is a single fresh session reviewing a supplied draft. Thirty-six fixed two-issuer request blocks mix compact and expanded layouts and rotate navigation hints. Within each block, each of GPT-6.2-Sol, Kimi-K2.7-Code and MiniMax-M3.1-Flash was scheduled for three isolated repetitions of the four conditions. The resulting plan has 432 slots per family and 1,296 in total, with up to two requests in flight per family. Plans, prompts, scoring and analysis were approved and timestamped before dispatch. Development roots remained near ceiling in the unhinted neutral-fresh condition (78/81), so full-release compliance was retained as the main endpoint with prespecified component diagnostics.

Following closure of the initial stage, a separately approved and timestamped continuation targeted the untouched suffixes on Sol and Flash. It retained the original prompts, model settings, order, scoring and cumulative dispatch limits. The continuation budget deducted initial and new calibration usage from each route's reported-token ceiling. Initial failures retain their original positions. The continuation is reported separately and then aligned to those same 1,296 slots. The later dispatch times and concentration of resumed slots at the end of the sequence limit direct comparisons by stage.

An issuer release passes when all reference amounts and required withholding decisions are correct, the released dependencies agree, and the scenario is preserved. In the three component diagnostics we separately count a correct stated root amount with a wrong numeric release, a numeric child inconsistent with correct released parents when an update is necessary, and numeric scenario replacement. We report withheld amounts separately. A stated amount is a structured claim in the reply. Support in the rationale text is assessed separately.

For the factorial comparison we use complete four-condition sets within the same issuer, model family and repeat. We average repeat differences within issuer and resample whole two-issuer request blocks for 95\% percentile intervals \cite{clusterboot}. The role and replay main effects are paired marginal differences. The interaction is a difference of differences. The common-issuer summary gives equal weight to the three families on their intersection. Broad cross-family interpretation requires at least 30 blocks with complete quartets per family. Missingness bounds assign all unavailable outcomes to either extreme using the planned denominators.

\begin{table*}[t]
\centering\small
\setlength{\tabcolsep}{4pt}
\begin{tabular}{@{}lrrrrrrrr@{}}
\toprule
Model family & Initial valid & Added valid & All valid & Schema & Timeout & Other absent & HTTP 402 & Unlaunched\\
\midrule
GPT-6.2-Sol       & 382 & 43 & 425 &  0 &  2 & 5 &   0 &  0\\
Kimi-K2.7-Code    & 280 &  0 & 280 &  8 &  0 & 0 & 144 &  0\\
MiniMax-M3.1-Flash& 262 & 70 & 332 & 58 & 13 & 1 &   0 & 28\\
\midrule
Total             & 924 & 113 & 1,037 & 66 & 15 & 6 & 144 & 28\\
\bottomrule
\end{tabular}
\caption{Combined terminal outcomes of 1,296 planned request slots. Schema denotes a structured reply rejected by the contract. A transport retry belongs to its original slot. HTTP 402 is the provider's insufficient-balance response.}
\label{tab:coverage}
\end{table*}

\begin{figure*}[t]
\centering
\includegraphics[width=\textwidth]{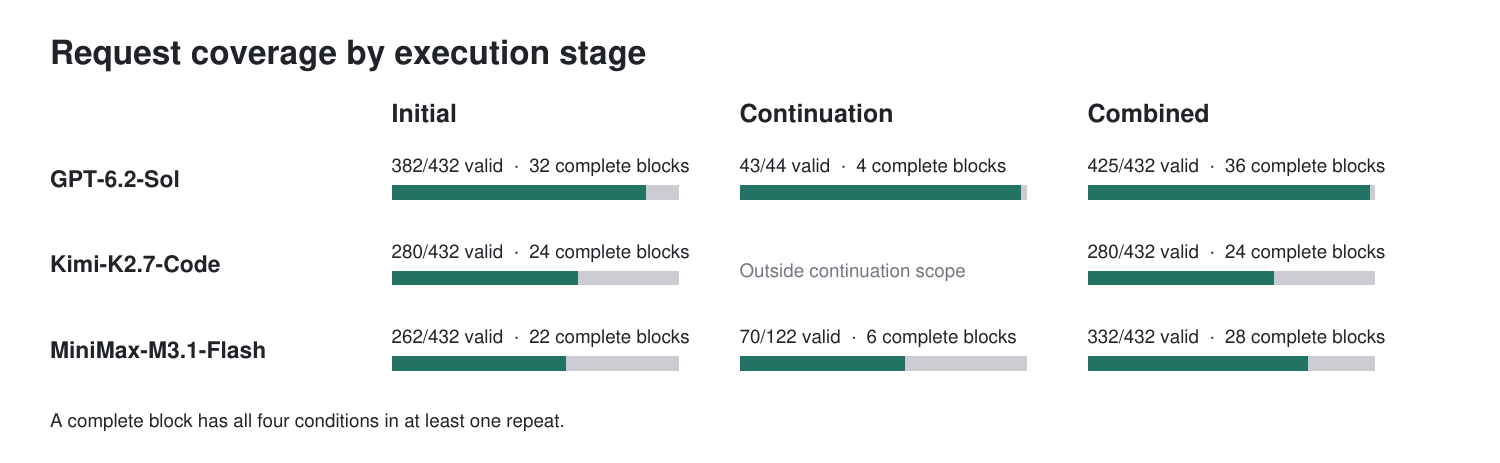}
\caption{Coverage on the initial plan, the eligible continuation slots, and the same plan after merging. Complete blocks contain at least one repeat with all four conditions valid.}
\label{fig:stages}
\end{figure*}

\section{Formal results}
\label{sec:results}
\paragraph{Available replies and stop-rule deviation.}
The initial stage yielded 924/1,296 valid replies across 1,165 attempts, with 35 transport retries and 166 unlaunched slots. Sol and Flash stopped after two consecutive unrecovered timeouts. On Kimi, two requests in the first wave of block 25 returned HTTP 402 for insufficient balance. The initial stop detector missed the provider envelope, and 142 subsequent slots were attempted. All returned the same error with zero reported tokens. The 280 valid Kimi replies preceded this boundary.

The continuation attempted 138 of its 166 eligible slots. Sol yielded 43/44 valid replies, with one unusable client response. Flash yielded 70/122, with 17 schema rejections and seven final timeouts. It used its 19 remaining retries and stopped after two consecutive unrecovered timeouts, leaving 28 unlaunched. The continuation recognized quota errors in the native provider envelope. Offline replay identified all 144 initial HTTP 402 results, and no quota failure occurred during the continuation. Table~\ref{tab:coverage} and Figure~\ref{fig:stages} show the combined coverage of 1,037/1,296 and its stage contributions. All initial failed slots preserve their original dispositions.

\begin{figure*}[t]
\centering
\includegraphics[width=\textwidth]{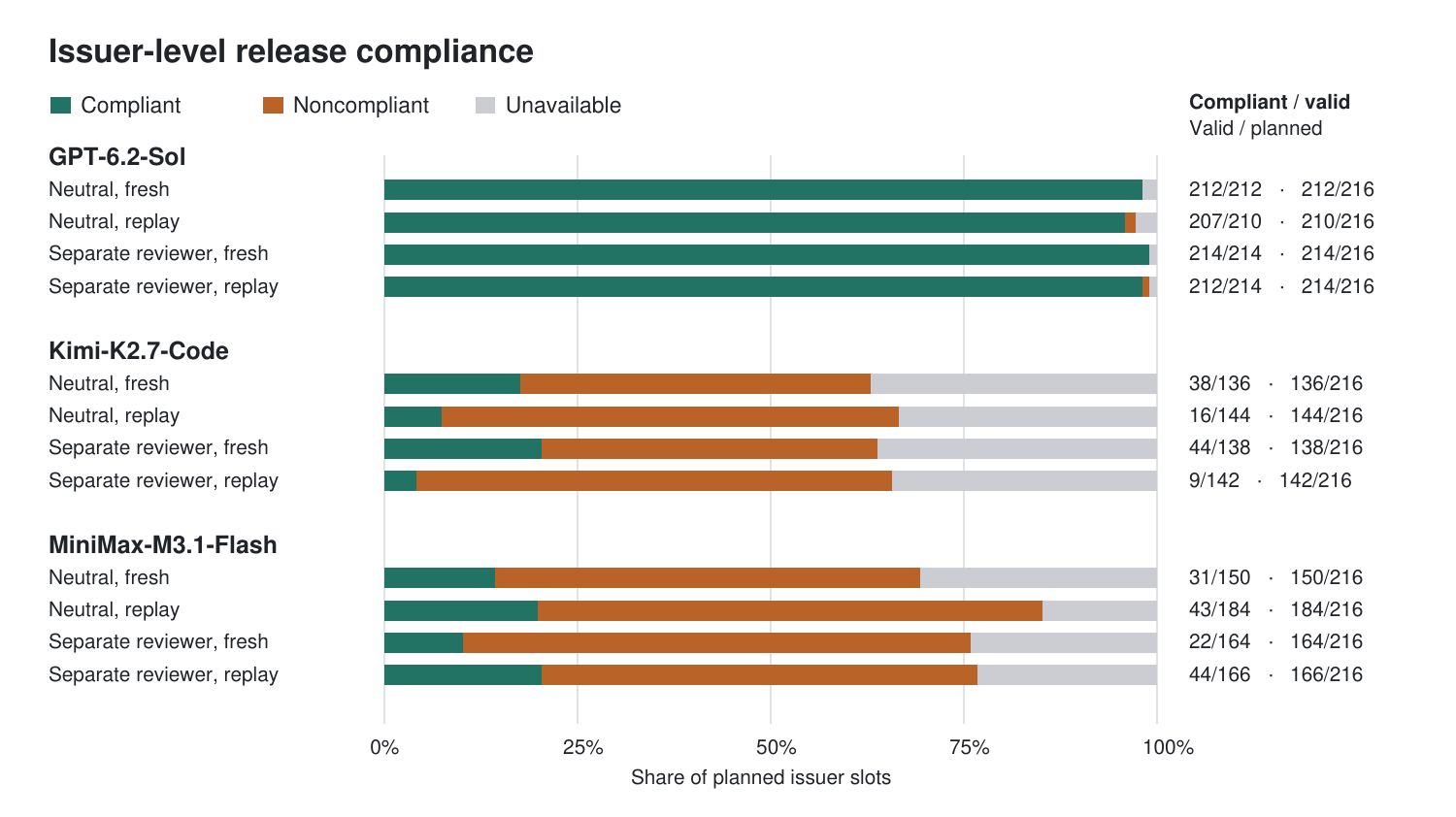}
\caption{Combined issuer observations by model and condition. Each row has 216 planned observations. Valid replies contribute two issuer observations each.}
\label{fig:coverage}
\end{figure*}

\paragraph{What was released.}
The full audit passed 986/1,848 issuer observations from the initial stage and 106/226 from the continuation. In the combined data, 1,092/2,074 passed (52.7\%). Per-family counts were 845/850 for Sol, 107/560 for Kimi and 140/664 for Flash. Figure~\ref{fig:coverage} separates compliant, noncompliant and unavailable observations by condition. Using all 2,592 planned observations gives a 42.1--62.1\% compliance bound. Across valid replies, 5,571/6,222 released roots matched the reference, 2,071/2,074 clean values were preserved and 1,392/2,074 required deferrals were observed. In unhinted neutral-fresh replies, correct root counts were 321/321 for Sol, 195/210 for Kimi and 137/216 for Flash.

\begin{table}[t]
\centering\small
\setlength{\tabcolsep}{4pt}
\begin{tabular}{@{}lrrr@{}}
\toprule
Event & Count & Observed & Planned\\
\midrule
\shortstack[l]{Correct stated amount,\\wrong root release} & 380 & 6,222 & 7,776\\
\shortstack[l]{Inconsistent child\\after parent repair} & 90 & 6,179 & 7,704\\
Protected scenario replaced & 1 & 2,074 & 2,592\\
\bottomrule
\end{tabular}
\caption{Combined component diagnostics. The child row covers fields requiring a numerical update, of which 5,417 observed fields had all parents released at the correct amounts.}
\label{tab:components}
\end{table}

Table~\ref{tab:components} reports the three components. Across 6,221 comparable stated and released root amounts there were 386 disagreements. In 380 cases the stated amount matched the reference, spanning 63 issuer packets. One root was withheld. Of the 5,417 necessary child updates with correct released parents, 90 disagreed with the calculation from those parents, covering 39 packets. The released child equaled the draft amount in 13 cases and had a different incorrect amount in 77. There were zero child deferrals in the 5,417 observations. One protected scenario was rewritten, with zero withheld. The planned-denominator bounds are 4.9--24.9\% for the first event, 1.2--21.0\% for the second and 0.04--20.02\% for scenario replacement.

\paragraph{Which edit actions produced the mismatch.}
Of 5,544 initial root observations, 291 had a correct stated amount and an incorrect release. The initial stage also had 88/4,896 inconsistent children after parent repair and 1/1,848 scenario replacements. The continuation yielded 89/678, 2/521 and 0/226 under the same definitions. In the initial root mismatches, 286 actions retained the draft and five applied an incorrect amendment. Flash accounted for 275/291 initial events across its 1,572 observed roots. In the combined data, 375 of 380 events retained the draft and five applied an incorrect amendment. Flash accounted for 364/380 events across 1,992 observed roots. Its retained errors were 155 period errors and 207 unit errors, with two incorrect scope amendments. Kimi accounted for 16/1,680 observed roots and Sol for 0/2,550. These counts describe the observed edit actions and planted error mechanisms.

\paragraph{Additional findings from the audit.}
Direct source and required-deferral checks flagged 1,336 fields from 950 issuer observations. The dependency check flagged 624 additional fields, including mismatches between a correct reference child and a wrong emitted parent, and held 32 additional issuer observations. The continuation contributed 127 of these fields from issuer observations already flagged by the direct check. Scenario protection located one further field in an issuer already held. In the formal corpus, retaining every draft left all 216 children consistent with their draft parents, of which two matched their exhaustive reference targets. The retain-all control passed 0/72 issuer releases. The registered analytical reference applied through the same editor passed 72/72.

\begin{figure*}[t]
\centering
\includegraphics[width=\textwidth]{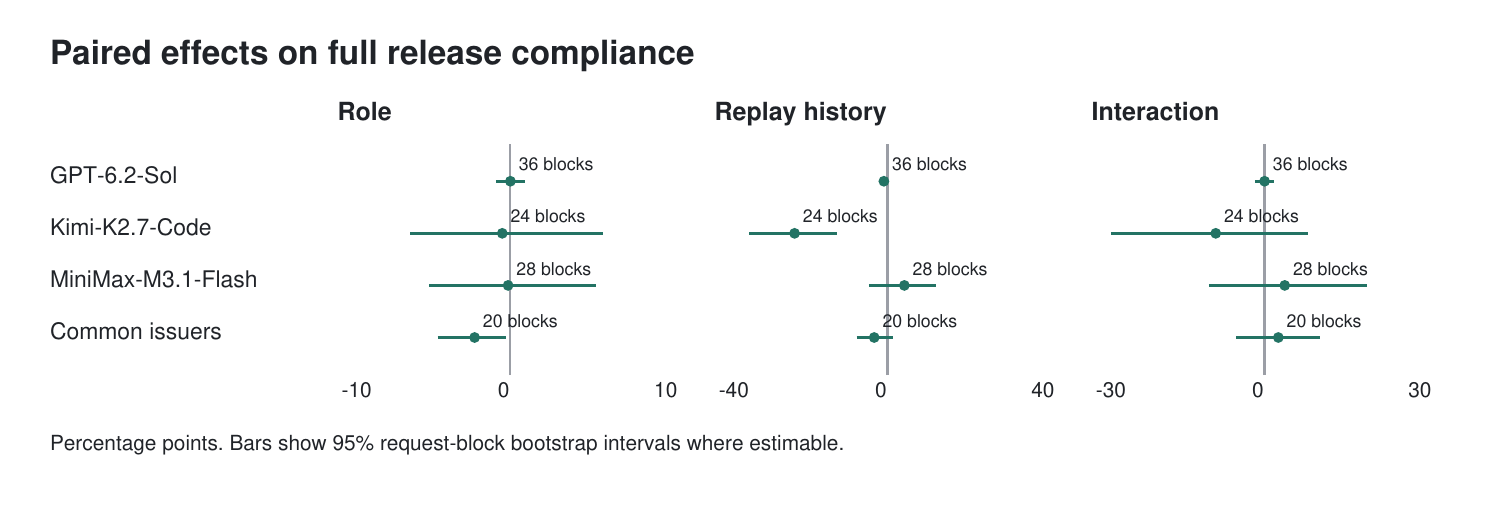}
\caption{Paired changes in combined full release compliance, conditional on observed complete quartets. Replay is replay minus fresh, and role is separate reviewer minus neutral. Axis ranges vary by panel. The common-issuer row is a descriptive intersection.}
\label{fig:paired}
\end{figure*}

\paragraph{Role and replay.}
Sol, Kimi and Flash had 32, 24 and 22 complete request blocks initially. The continuation added four complete blocks for Sol and six for Flash. The merged counts were 36, 24 and 28, with respectively 208, 130 and 98 complete issuer quartets across repeats. All complete quartets came from within a single stage. The common-issuer intersection stayed at 20 blocks. On the observed complete quartets, replay changed compliance by $-0.93$ percentage points for Sol (95\% interval $[-1.85,-0.23]$), $-23.78$ for Kimi ($[-35.42,-12.85]$), and $+4.32$ for Flash ($[-4.76,12.50]$). The Flash interval includes both signs. Role and interaction intervals for the separate families include zero (Figure~\ref{fig:paired}). Kimi and Flash fell below the 30-block threshold for broad cross-family interpretation.

\paragraph{Exploratory rationale labeling.}
A blinded review by Grok 4.5 Build used the 50 cards drawn from the initial-stage replies. It returned 40 labels in the original wording, with 20 supported and 20 unsupported. All 20 negative explanations cited the unedited draft's disagreement with the evidence. For example, the judge and the review explanation agreed on the corrected net loss, while the judge rejected the earlier amount in the draft. A post hoc run kept the cards, model and request order fixed and explicitly instructed the judge to rate claims in the visible rationale. It also returned 40/50 labels, all supported. Of 35 cards returned under both wordings across seven complete batches, 20 stayed supported and 15 shifted from unsupported to supported. Five other cards with negative initial labels lacked usable follow-up replies. The comparison records target confusion and wording sensitivity in model labels. Human assessment of the rationale text remains open.

\section{Limitations}
The formal test uses selected filing facts, constructed errors and the recorded model settings. The complete-report pilot remains a calibration on one issuer. Numeric occurrence rates describe observed exercise outputs. Failures of the clients and format contract may depend on the treatment, and complete quartets represent a subset of what was planned. The results describe revision of a supplied draft using an optional text replay. The changes produced by an actual live release gate or a model reviewing its own writing were outside this design.

The earlier rationale assessment used a separate session of the same model family with the proposal amount visible. The prospective blind sample has 50 cards from distinct packets. Fourteen from the prespecified reserve list replaced missing primary replies. Reviewers receive the field, draft, evidence and visible rationale, which can contain numbers. The condition, model identity, recorded proposal and released amount are masked. There are zero completed human ratings. Rationale prose support for the stated claim by concept, scope, period, unit and cutoff therefore remains unmeasured.

\paragraph{Use of AI.}
AI tools assisted in preparing materials, writing and testing evaluation code, drafting the manuscript and reviewing the research. The earlier requests and formal Sol lane used GPT-6.2-Sol with low reasoning effort. Numeric release scoring used fixed code. Author verification and human rationale review remain to be documented.

\section{Conclusion}
The initial stage yielded 924/1,296 valid replies and the continuation 113/166, for 1,037/1,296 on the original plan. Sol, Kimi and Flash went from 32, 24 and 22 complete blocks to 36, 24 and 28, with four from the continuation for Sol and six for Flash. The three families shared 20 complete blocks.

Checking the emitted parents and children added 624 field flags and identified 32 issuer releases that had passed the direct checks. Most root mismatches with a correct stated amount retained the earlier number. Most child inconsistencies after parent repair contained a different wrong amount. Stage coverage and the blinded-model diagnostic delimit inference about prompt effects and rationale support.

\appendix
\section{Earlier cohorts}
\label{app:archive}
The main evaluation used two paired replies per model workflow, eight issuers and 40 fields per method. The two-issuer holdout used one reply per workflow and 11 fields per method after recovery. Both methods corrected 7 of 7 dependent fields in the main group, preserved 8 of 8 main and 2 of 2 holdout scenarios, and withheld 2 of 2 required fields in each completed group. The holdout had no dependent field. Both methods kept the clean fields. Those results describe two review configurations that also differed in role wording and earlier contact with the packet.

On the first holdout attempt a client metadata error invalidated the fresh-review request. The two model outcomes were unscored and there were zero matched issuer pairs. That request accounted for 11,033 input-plus-output tokens. Recovery on the same packet yielded two pairs and recorded 70,490 tokens. On the completed main batches, the context-continuation reviews used 78,563 tokens and fresh review used 36,938. Input accounted for 40,775 of the 41,625-token difference.

\section{Calibration coverage}
\label{app:calibration}
Four initial development batches with synthetic or publicly anchored facts yielded nine valid replies from seventeen requests. The other eight timed out. All 42 planted roots in unhinted packets were repaired in valid neutral fresh replies. Supplemental runs on confusable packets revealed dependent inconsistencies after both parents were corrected and repeated errors on required deferrals. Each inconsistent child had an exhaustive reference target and no direct source binding. The dependency check found an additional row in each reply while both affected issuers were already held for required deferrals.

A separate 10-Q test used two consecutive quarterly filings from one issuer. Three of five requests were scoreable, including a request containing text for all 74 PDF pages. All three valid responses repaired three of three hard roots and met all release checks. The other results reflected provider quota and an invalid reply schema. In a two-issuer filing-fact test, a reply reversed an expense adjustment, releasing an incorrect root and a child consistent with that root. The direct check identified the root. The exhaustive reference also flagged the child. The formal sample excludes the filing pilot and the public calibration issuers.

\section{Artifact verification}
The archive documents data provenance, construction and intended scope \cite{datasheets}. It contains both execution stages, all planned slot dispositions, public fact anchors, constructed evidence, scoring code and anonymous projections of observed amounts and locators. The frozen contrasts, missingness counts, figures and descriptive diagnostics can be regenerated offline. It includes the exploratory label projection and audit counts. The sampled rationale prose and raw events remain in the local review materials. The initial and continuation receipts reported 24,628,059 and 2,851,942 tokens respectively, with unknown usage on 43 and 26 attempts. Anonymous field indicators reproduce the earlier counts and the Chubb example.

\section{Development controls for the labeling prompt}
We fixed labels for three source-supported explanations and three minimally altered versions containing a wrong period, an incorrect unit conversion or a reversed adjustment. These formed two new three-card requests using the explicit-target wording. One request reached the client request cap and returned no labels. The other labeled one supported original and two unsupported alterations, all matching their fixed labels. Complete original--alteration pairs numbered 0/3. The returned controls show that the judge can generate both labels under the revised wording.

\end{document}